\documentclass[aps,prl,preprint,amsmath,amssymb]{revtex4-2}
\usepackage{graphicx,bm}
\usepackage{xcolor}

\DeclareRobustCommand{\userrevision}[1]{#1}

\AtBeginDocument{%
  \pdfstringdefDisableCommands{%
    \def\userrevision#1{#1}%
  }%
}

\usepackage[hidelinks]{hyperref}
\begin{document}
\title{A density-free path to ignition from integrated transport and plasma-wall interaction}
\author{Jiaxing Liu}
\affiliation{State Key Laboratory of Advanced Electromagnetic Technology,
International Joint Research Laboratory of Magnetic Confinement Fusion
and Plasma Physics, School of Electrical and Electronic Engineering,
Huazhong University of Science and Technology, Wuhan, Hubei 430074, China\\
Fusim Technology (Wuhan) Co., Ltd., Wuhan, Hubei 430206, China}
\author{Ping Zhu}
\email{zhup@hust.edu.cn}
\affiliation{State Key Laboratory of Advanced Electromagnetic Technology,
International Joint Research Laboratory of Magnetic Confinement Fusion
and Plasma Physics, School of Electrical and Electronic Engineering,
Huazhong University of Science and Technology, Wuhan, Hubei 430074, China\\
Department of Nuclear Engineering and Engineering Physics,
University of Wisconsin--Madison, Madison, Wisconsin 53706, USA\\
Fusim Technology (Wuhan) Co., Ltd., Wuhan, Hubei 430206, China}
\author{Dominique Franck Escande}
\affiliation{Aix-Marseille Universit\'{e}, CNRS, PIIM,
UMR 7345, Marseille, France}

\begin{abstract}
The attainable density of a burning plasma set by the coupled evolution of heat transport, impurity radiation, and plasma-wall interaction has been found well above the Greenwald limit in a tokamak regime. Increased fuel density
substantially enhances the thermal D--T fusion gain despite slight
reductions in ion temperature and fusion reactivity.
These integrated transport and plasma–wall interaction results identify a potential path toward ignition with high density at start-up as in stellarators.

\end{abstract}
\maketitle

\textit{\textbf{Introduction.}}
Achieving fusion ignition is a central goal of magnetic confinement fusion research. 
\userrevision{The Lawson criterion for ignition requires a sufficiently large product of electron density $n$ and energy confinement time $\tau_E$ at a given temperature $T$ \cite{Lawson_1957}, with ignition conditions now commonly characterized by the fusion triple product $nT\tau_E$ \cite{Wurzel_2022}.} Recent studies have further shown that ignition accessibility depends critically on radiation, transport, and impurity losses \cite{Delgado_2026}. Conventional tokamak ignition scenarios face challenges in improving each of these parameters: plasma density is often constrained by the empirical density limit \cite{Greenwald_1988,Greenwald_2002}, achieving high temperatures requires substantial heating, and improving energy confinement requires suppressing transport losses. These challenges motivate exploring whether higher-density operation can provide an alternative path toward ignition by easing the requirements on temperature and energy confinement.

Stellarator experiments have achieved densities exceeding conventional tokamak Greenwald estimates for comparable magnetic field and major radius \cite{Pedersen_2019}. Inspired by stellarator start-up, experiments on J-TEXT and EAST have demonstrated increased density access by raising the pre-filled gas pressure and/or the electron cyclotron resonance heating (ECRH) power during Ohmic start-up \cite{jxliu2023,Ding2024JTEXTOverview,jxliu2026}. EAST reached line-averaged densities of $(1.3-1.65) n_G$, with progressive improvement over successive discharges \cite{jxliu2026}. These experiments were motivated by plasma-wall self-organization (PWSO) theory \cite{escande2022}, and their results are consistent with its predictions \cite{jxliu2023,jxliu2026}. PWSO extends the radiative power-balance model of Zanca et al., which describes density limits in tokamaks, reversed-field pinches, and stellarators \cite{Zanca2017}. Through delayed feedback among the heat flux to plasma-facing components, impurity sputtering, and impurity radiation, PWSO predicts a ``density-free" regime at sufficiently low target-region plasma temperatures, where suppressed sputtering substantially relaxes the associated radiative density constraint \cite{escande2022}. \userrevision{This density-free regime has recently been accessed experimentally on EAST \cite{jxliu2026}.}%

Reduced burning-plasma models have incorporated radiation and $\alpha$-particle heating \cite{jxliu2025a}. In burning plasmas, however, density and temperature profiles, impurity radiation, and fusion self-heating evolve together. Although higher fuel density enhances fusion production, increased radiative losses and reduced ion temperature may offset this advantage. The key question is therefore whether the density-free regime \userrevision{persists under these coupled effects and} can support radiatively stable, high-gain burning plasmas, thus potentially opening an alternative high-density path toward ignition.

In this Letter, we couple the PWSO model to \userrevision{a} 1.5D integrated transport code to investigate density access and fusion performance in burning plasmas, including radial particle and energy transport, impurity transport, fuel bremsstrahlung, and $\alpha$-particle heating. We find that the density-free branch persists at low target-region plasma temperatures despite the coupled effects of transport, radiation, and self-heating. This branch supports radiatively stable states far above the Greenwald limit, reaching approximately $5.7n_G$ with a thermal D--T fusion gain of $Q_{\rm DT}\approx110$. Despite a decrease in ion temperature, increased fuel density substantially enhances fusion gain, offering a potential high-density path toward ignition through \userrevision{the integrated transport and} plasma--wall interactions.

\textit{\textbf{Integrated transport-PWSO model.}}
We couple the PWSO model with the 1.5D integrated
transport code BALDUR, which evolves radial particle and thermal profiles
together with the axisymmetric equilibrium \cite{Singer1988,LAO1982}.
Thermal transport uses the mixed Bohm/gyro-Bohm transport model, which has been tested against experimental
temperature and density profiles in integrated simulations, including
JET and DIII-D comparisons \cite{Erba1997,Hannum2001}. Its local coefficients
are recomputed from the evolving profiles and magnetic equilibrium. All simulations  adopt CFETR-relevant parameters
\userrevision{where the major radius} $R=7.2$ m, \userrevision{the minor radius} $a=2.2$ m, 
\userrevision{the toroidal magnetic field} $B_t=6.5$ T and \userrevision{the plasma current} $I_p=13$ MA, with equal D and T
fuel fractions and 80 MW of auxiliary heating \cite{Zhuang_2019,Chen_2021}.

The plasma--wall feedback is closed by coupling the power
crossing the last closed flux surface (LCFS) to the sputtered-impurity
source: core transport sets the incident power, the wall supplies
impurities, and their radiation feeds back on the plasma profiles and
the power reaching the wall
\begin{equation}
 \begin{aligned}
 \dot N_{Z,\mathrm{src}}(t)&=K(T_t)
 \max[P_{\mathrm{LCFS}}(t-\tau_d),0],\\
 K(T_t)&=\frac{fI(T_t)}{eT_t},
 \end{aligned}
 \label{eq:prl_source}
\end{equation}
\userrevision{where \(\dot N_{Z,\mathrm{src}}\) is the rate of sputtered impurity particles entering the confined plasma,} $P_{\mathrm{LCFS}}$ is the sum of the electron and
ion heat flows \userrevision{across} the LCFS, $f$ is the impurity
penetration factor, $e$ is the elementary charge, and $I(T_t)$ is the
sputtering-yield integral \cite{YAMAMURA1996}. 
The effective delay $\tau_d=2$ s represents the combined
response time for heat transport from the LCFS to the wall
and the subsequent transport and ionization of sputtered
impurities. Here \(T_t\) denotes the target-region plasma 
temperature, which controls the energy-averaged sputtering yield and 
the impurity source per unit wall power. It is scanned independently of 
the fixed 1 keV electron and ion thermal boundary conditions.
The impurity radiation is calculated from the evolving
impurity density as
\begin{equation}
 P_Z(t)=\int n_e(r,t)n_Z(r,t)L_Z[T_e(r,t)]\,\mathrm dV.
 \label{eq:prl_radiation}
\end{equation}
Here $n_Z$ is the impurity density and $L_Z$ is the
impurity cooling coefficient. Through coupled impurity
and energy transport, radiative losses modify
$P_{\mathrm{LCFS}}$ and hence the subsequent impurity
source, completing the plasma--wall feedback loop.

\userrevision{For a direct comparison with the 0D PWSO reference, we retain the same sputtering model and common physical parameters in the baseline integrated model.}
To isolate the effects of individual physical processes on
plasma--wall feedback, we compare seven integrated model series.
\userrevision{Model} C0-Eoff is a reduced PWSO-like reference \userrevision{model} with constant
impurity diffusion and cooling coefficients\userrevision{,} and \userrevision{with several} selected
neutral-related energy terms \userrevision{excluded}; \userrevision{model} C0 restores these
energy terms. Neutral-particle transport, ionization,
and fueling remain active in \userrevision{model} C0-Eoff.
\userrevision{Models} T and R introduce profile-dependent impurity transport
and temperature-dependent impurity cooling, respectively,
while \userrevision{model} TR combines both. \userrevision{Model} TRB adds D/T bremsstrahlung,
and \userrevision{model} TRBA further includes $\alpha$-particle heating in
the electron and ion energy equations.
Profile-dependent impurity transport combines anomalous
diffusion with multispecies neoclassical contributions
\cite{houlberg1997}.

At each fixed $T_t$, candidate stable states are evaluated
over a 230 s observation interval after relaxation.
An operational density-limit interval is identified when
a qualified stable state is bracketed by \userrevision{the minimum} higher-density
state exhibiting growing impurity-radiation oscillations.
The thermal D--T fusion gain is defined as
$Q_{\rm DT}=\langle P_{\rm DT}\rangle/P_{\rm aux}$,
where $P_{\rm DT}$ is calculated from the radial
D--T fusion reaction rate using 17.6 MeV per reaction,
and $P_{\rm aux}=80$ MW is the auxiliary
heating power. The radiation-growth criterion is specified
in the End Matter.

\label{sec:limits}

\textit{\textbf{Persistence of the density-free regime.}}
At fixed target-region temperature, the sputtering
coefficient $K(T_t)$ determines the impurity production per unit power
reaching the LCFS. Lowering $T_t$ suppresses sputtering and weakens the
wall impurity source, thereby opening access to higher plasma densities \userrevision{due to less radiation from sputtered impurities}.
In the integrated model, however, the resulting density access also
depends on the evolving radial profiles, impurity transport and radiative
feedback.

\begin{figure}[tbp]
\centering
\includegraphics[width=\linewidth]{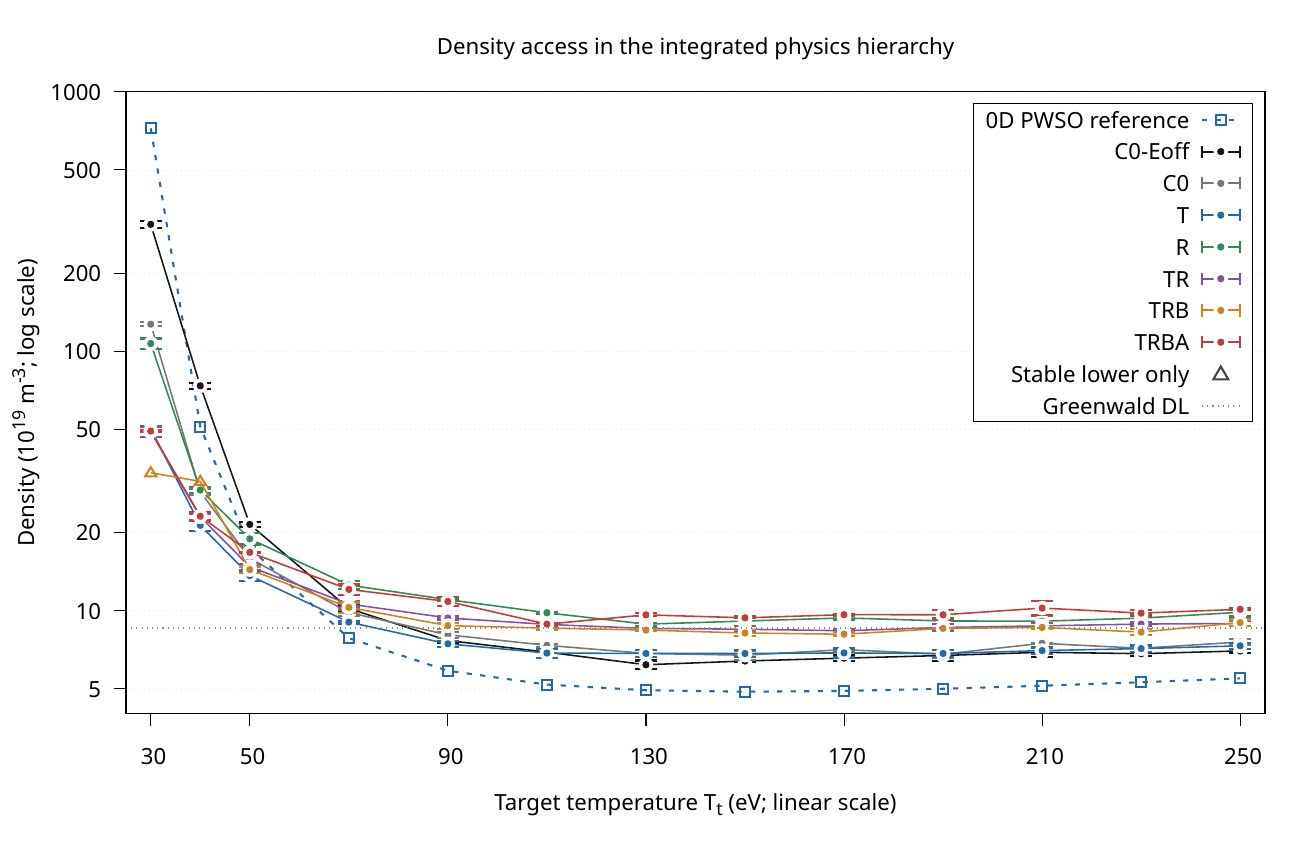}
\caption{\userrevision{Density limits as functions of the divertor target-region temperature for the} seven integrated \userrevision{model} together with the 0D PWSO reference (dashed blue). Filled markers and interval bars denote stable-to-growing brackets, while open triangles indicate stable lower bounds when a growing endpoint is unresolved. The dotted line indicates the Greenwald reference. The full TRBA series includes a qualified stable state near $5.7n_G$ at $T_t=30$ eV. The intervals reflect the finite resolution of the density scans rather than unique asymptotic thresholds.}
\label{fig:prl_density_access}
\end{figure}

Figure~\ref{fig:prl_density_access} summarizes the density
access obtained from the integrated simulations. The seven integrated
\userrevision{model} series are shown together with the PWSO 0D prediction. The Greenwald density is plotted as an empirical reference.
\userrevision{Model} C0-Eoff retains the strong target-temperature dependence, while radial profile evolution changes the
quantitative density values. The \userrevision{PWSO} 0D curve \userrevision{shows} the same
target-temperature trend.
More importantly, the full comparison shows that the low-target-temperature
density-free branch persists as 
\userrevision{the radial particle and energy transport, the profile-dependent impurity transport, the radiative losses, and the} $\alpha$-heating physics are \userrevision{additionally} included. In the TRBA model, a qualified stable state
at $T_t=30$ eV reaches a density of approximately $5.7n_G$.
\userrevision{Although the quantitative density limits depend on the additional physics and associated model parameters, the persistence of the density-free branch across all seven model series suggests that its underlying mechanism is not specific to any individual physics extension considered here.}

\begin{figure*}[tb]
\centering\includegraphics[width=\textwidth]{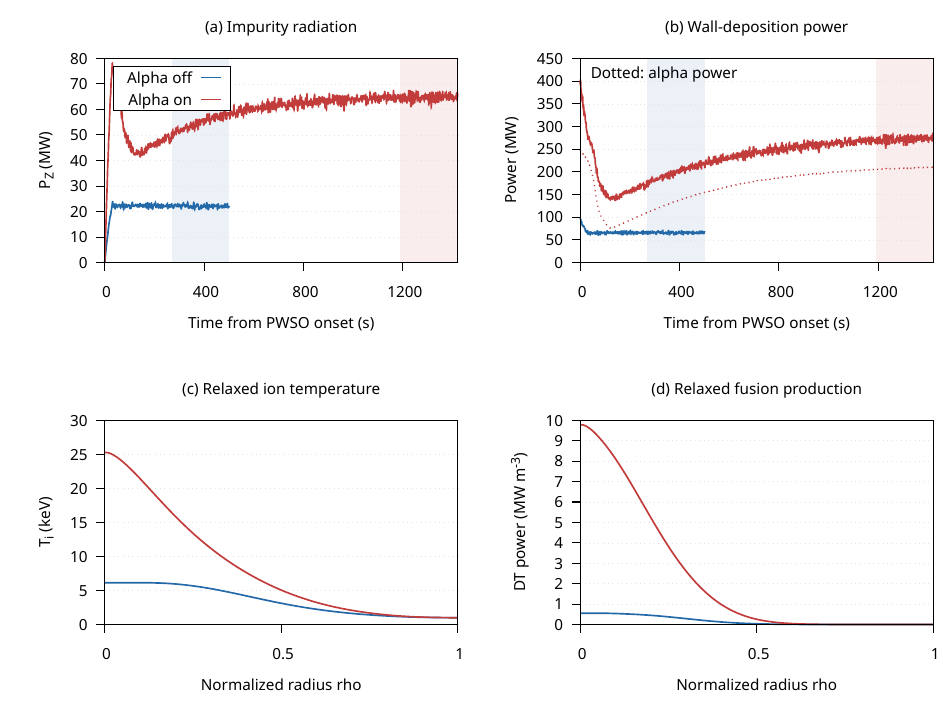}
\caption{Coupled $\alpha$-particle heating and wall response at fixed $T_t=40$ eV
and $\bar n_e=1.6\times10^{20}\,\mathrm{m}^{-3}$, with $\alpha$-particle deposition
off (blue) and on (red). (a) Impurity radiation and (b) outward LCFS
\userrevision{heat flux} from PWSO activation \userrevision{as functions of time}; the dotted curve is deposited $\alpha$-particle power.
Shading marks the 230 s \userrevision{-- time window before the end of each simulation}. (c) Ion temperature and
(d) total thermal DT fusion power density \userrevision{as functions of normalized minor radius} near the centers of the
\userrevision{corresponding 230s -- time window}.}
\label{fig:prl_alpha_compact}
\end{figure*}

\textit{\textbf{Fusion gain and the path toward ignition.}}
Figure~\ref{fig:prl_alpha_compact} compares relaxed
states with $\alpha$-particle deposition switched off and on
at the same target-region temperature and density.
\userrevision{$\alpha$-particle} deposition increases the core ion temperature
and fusion production, but also raises the LCFS
\userrevision{heat flux}, impurity source, and absolute impurity
radiation. However, impurity radiation increases
less than the LCFS \userrevision{heat flux}, reducing the radiative
fraction of the wall-driving power. \userrevision{$\alpha$}-particle
self-heating therefore modifies the plasma--wall
feedback rather than acting solely as an additional
core energy source. The TRB--TRBA comparison
further indicates that the net effect of \userrevision{$\alpha$}-particle
heating on density access depends on $T_t$,
reflecting competition between enhanced core
thermal support and increased wall-driven
impurity production.

\clearpage

\clearpage

\begin{figure}[tb]
\centering
\includegraphics[width=\linewidth]{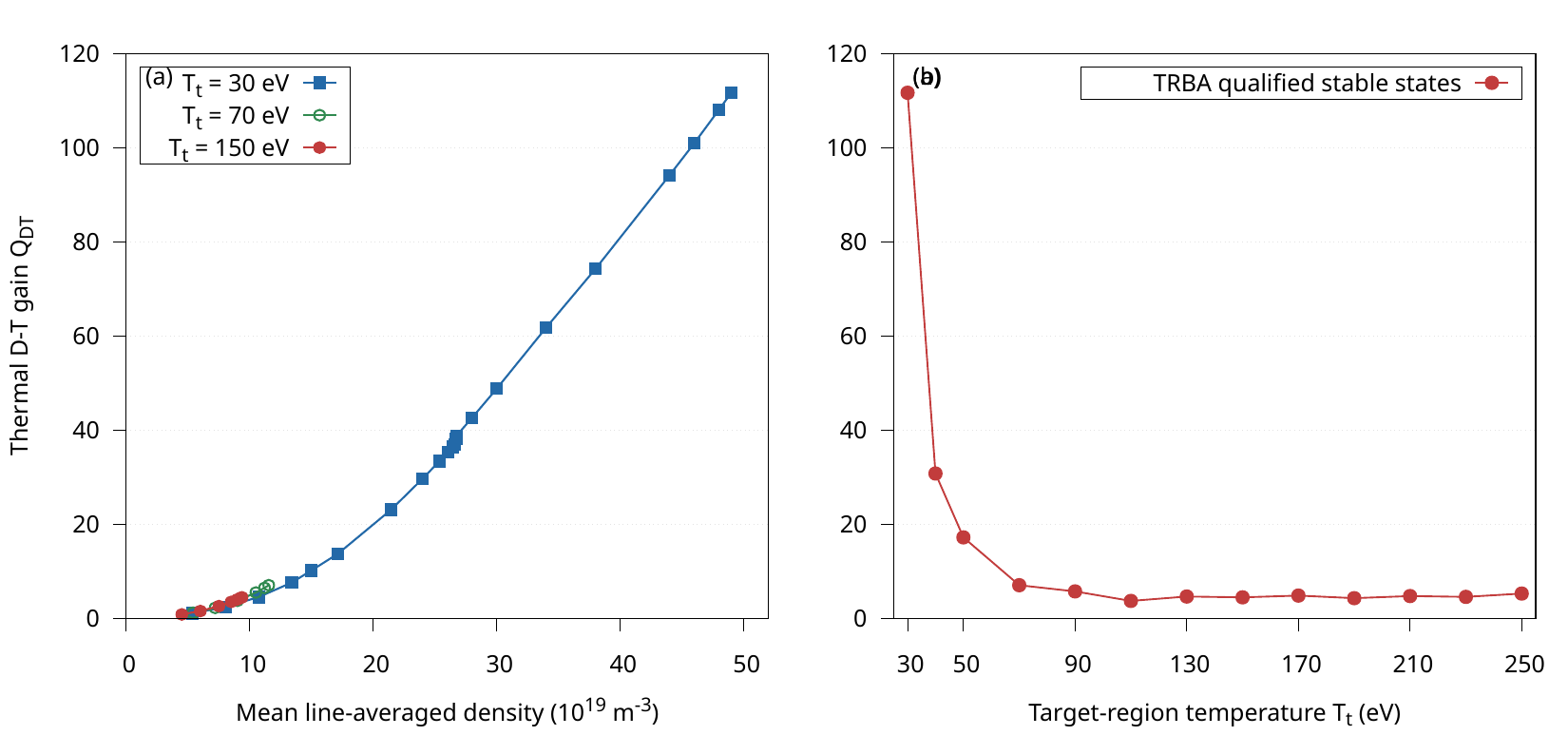}
\caption{Thermal D--T fusion gain in the $\alpha$-heated TRBA
model. (a) $Q_{\rm DT}$ versus mean line-averaged density at fixed
target-region temperatures of 30, 70, and 150 eV. (b) $Q_{\rm DT}$ at the
highest qualified stable density for each target-region temperature. All
gains are normalized to the nominal 80 MW auxiliary heating. Each point
represents a time-weighted average over the 230 s \userrevision{of} observation \userrevision{time window}. In
(b), states are selected by their qualified stable density rather than by
the maximum sampled gain.}
\label{fig:prl_gain_combined}
\label{fig:prl_gain_density}
\end{figure}

Figure~\ref{fig:prl_gain_combined}(a) shows the thermal D--T
fusion gain as a function of mean line-averaged density in the \userrevision{$\alpha$}-heated
TRBA model. At each fixed target-region temperature, increasing density
substantially enhances the gain along the radiatively stable branch. This
trend is particularly pronounced at $T_t=30$ eV, where a qualified stable
state reaches $Q_{\rm DT}\simeq112$ at
$\bar n_e\simeq4.9\times10^{20}\,\mathrm{m}^{-3}$, or approximately
$5.7n_G$.

The origin of this enhancement can be separated into the
reacting-fuel overlap and its fuel-density-weighted reactivity,
\begin{equation}
 \overline Q_{\mathrm{DT}}=
 \frac{E_{\mathrm{DT}}}{P_{\mathrm{aux}}}
 \mathcal O\,\mathcal R_{\mathrm{DT}}^{(\mathcal O)},
 \label{eq:prl_gain_factors_main}
\end{equation}
where
\begin{equation}
 \mathcal O=\left\langle\int n_Dn_T\,\mathrm dV\right\rangle_t,
 \qquad
 \mathcal R_{\mathrm{DT}}^{(\mathcal O)}=
 \frac{\left\langle\int n_Dn_T\langle\sigma v\rangle(T_i)\,\mathrm dV\right\rangle_t}
 {\left\langle\int n_Dn_T\,\mathrm dV\right\rangle_t}.
\end{equation}
Here $E_{\mathrm{DT}}=17.6$ MeV and
$P_{\mathrm{aux}}=80$ MW. Along the $T_t=30$ eV scan, increasing the mean
density from $2.8\times10^{20}$ to $4.9\times10^{20}\,\mathrm{m}^{-3}$
increases $\mathcal O$ by a factor of approximately $3.1$, while the
weighted reactivity decreases by about $15\%$. The increase in fuel density
therefore more than compensates for the reduced ion-temperature reactivity,
producing an approximately $2.62$-fold increase in fusion gain.

The relatively weak temperature response is consistent with
the mixed Bohm/gyro-Bohm transport closure, in which the heat inventory and
diffusive heat flux both contain explicit density factors, \userrevision{whereas} the local
diffusivities depend on the evolving temperature gradients and magnetic
equilibrium rather than scaling directly with density. Density-dependent
changes in the current and safety-factor profiles further modify the core
transport. Together with the increased core \userrevision{$\alpha$-particle} heating and the suppressed
impurity source at low target temperature, these effects limit the temperature
reduction to the plasma core rather than producing a global thermal collapse.


Figure~\ref{fig:prl_gain_combined}(b)
shows the gain at the highest qualified stable density for each
target-region temperature. The low-target-temperature branch supports
substantially higher gain than the intermediate- and high-temperature
branches because it permits access to stable high-density states, despite
the accompanying reduction in ion temperature. These results \userrevision{suggest the}
plasma--wall self-organization as a \userrevision{potentially robust} high-density path toward
ignition through increased fuel density.

\textit{\textbf{Summary and discussion.}}
By \userrevision{integrating} plasma--wall self-organization with \userrevision{core plasma}
transport, we identify \userrevision{the persistence of} a high-density operating \userrevision{regime well above Greenwald limit in the presence of} impurity transport, radiation, neutral-energy exchange and $\alpha$-particle heating. In the full TRBA model, a radiatively stable state reaches
approximately $5.7n_G$ and a thermal D--T fusion gain of
$Q_{\rm DT}\approx112$.
The gain enhancement is primarily driven by the increased
reacting-fuel density, which more than compensates for the moderate reduction
in ion temperature and fusion reactivity. At the highest-density state,
deposited $\alpha$-particle power reaches approximately $1.79$ GW, indicating strong
plasma self-heating. 
These results establish a potential high-density path at start-up like in stellarators toward ignition through the integrated transport and plasma--wall
interaction, in which increased fuel density provides access to high fusion
gain without requiring a comparable increase in core temperature.

The present model prescribes the target-region temperature 
independently of the core thermal boundary conditions and does not evolve 
a self-consistent core--scrape-off-layer--divertor system. 
Quantitative predictions would further benefit from more first-principle based models of thermal transport and boundary conditions.

\begin{acknowledgments}
This work is supported by the National MCF Energy R\&D Program of China
under Grant No.~2019YFE03050004, the U.S. Department of Energy
under Grant No.~DE-FG02-86ER53218, and ENN's Hydrogen-Boron Fusion Research Fund (Grant Number: 2026ENNHB01-024). 
ChatGPT (OpenAI, GPT-5.6, GPT-6, GPT-6.1, and GPT-6.2) was used to assist in developing and debugging Python scripts for post-processing the BALDUR simulation outputs. The authors directed the development of these scripts and verified their outputs. The AI tool was not used to independently interpret the results or formulate the scientific conclusions. The authors take full responsibility for the content of the manuscript. 
Computations were performed on the
Public Service Platform of High Performance Computing at the Network
and Computing Center of HUST.
\end{acknowledgments}
\bibliographystyle{apsrev4-2}
\bibliography{references}

\clearpage
\appendix
\section*{End Matter}
\section{Density-limit identification}
\label{sec:prl_density_criterion}

Each candidate stable state is evaluated for a complete 230 s
observation  \userrevision{window before the end of simulation}. Stable  \userrevision{state identification} requires density tracking within
$1\%$, a hot and unclipped state with positive current and delayed LCFS power,
and stationary radiation and thermal profiles. An isolated radiation peak is
not assigned a growth rate; it supports a lower bound only when the complete
observation  \userrevision{window} remains stationary and all other quality checks pass. An
operational density interval pairs such a stable state with a higher-density
state that satisfies the radiation-growth criterion. The interval \userrevision{bar} therefore
reflects the finite density-scan resolution, rather than a unique  \userrevision{range of} asymptotic
threshold.

For a radiation peak $(t_k,P_k)$ between neighboring troughs
$(t_l,P_l)$ and $(t_r,P_r)$, the lower envelope and half-amplitude are
\begin{equation}
 B_k=P_l+(P_r-P_l)\frac{t_k-t_l}{t_r-t_l},\qquad
 A_k=\frac{P_k-B_k}{2}.
 \label{eq:prl_radiation_amplitude}
\end{equation}
Resolved half-amplitudes satisfy
$A_k/[(P_k+B_k)/2]\geq0.05$ and
$A_k\geq\max(5\sigma,10^{-6}\,\mathrm{MW})$. 
The effective noise scale $\sigma$ is estimated from the median absolute deviation of the residual between the raw radiation and the smoothed detection signal, \userrevision{using the standard Gaussian consistency factor of 1.4826.} Peaks and troughs are located using the smoothed signal, with their times and power values determined from the raw signal.

\begin{figure*}[t]
\centering
\includegraphics[width=\textwidth]{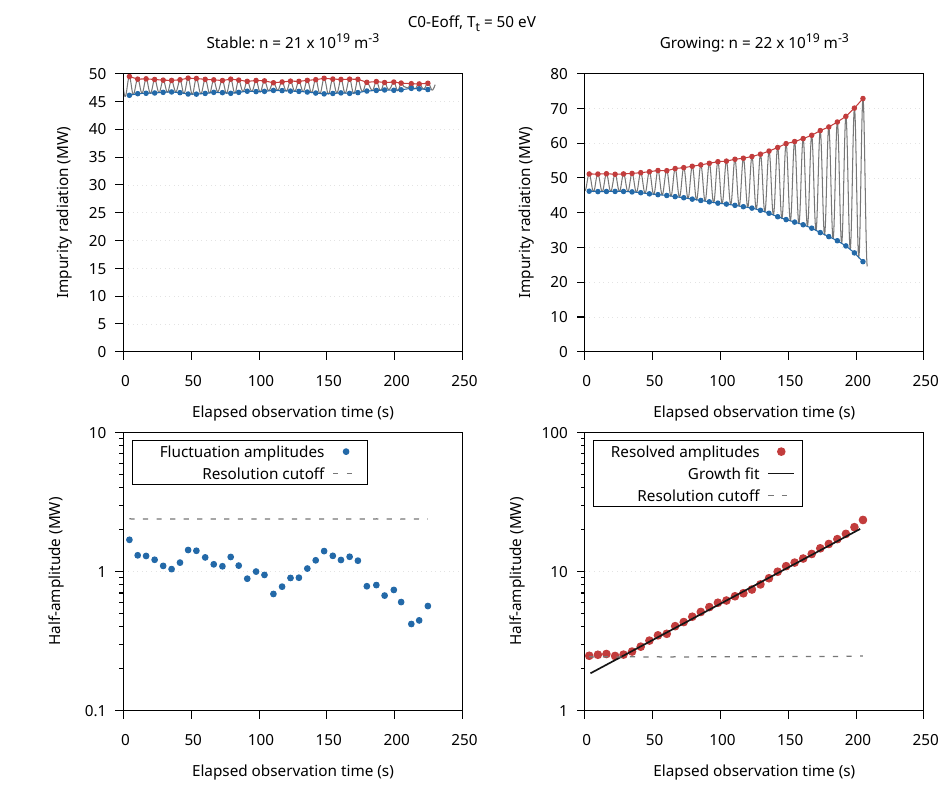}
\caption{Radiation-growth criterion for neighboring C0-Eoff states at $T_t=50$ eV and prescribed densities $21$ and $22\times10^{19}\,\mathrm{m}^{-3}$. Upper panels show the raw impurity radiation, detected peaks and interpolated lower envelope. Lower panels show half-amplitudes on logarithmic axes and the resolution cutoff. The lower-density fluctuations remain unresolved, whereas the higher-density state satisfies the positive lower 95\% confidence bound required by the finite-window Theil--Sen growth test. Time axes begin at each displayed interval.}
\label{fig:prl_radiation_criterion}
\end{figure*}

The growth rate is obtained from a Theil--Sen fit of $\ln A_k = c + bt_k$ at the actual peak times. A growing state requires at least three consecutive resolved peaks and a positive lower 95\% confidence limit for $b$. States not satisfying the growth criterion are classified as stable only if all stability checks are passed; otherwise, they remain unresolved. \userrevision{Figure~\ref{fig:prl_radiation_criterion} illustrates the application of these criteria to neighboring stable and growing states.}

\end{document}